\documentclass[aps,onecolumn,notitlepage,showpacs,showkeys]{revtex4-2}
\usepackage{amsmath}
\usepackage{color}
\usepackage{graphicx}
\usepackage{subcaption}

\begin{document}

\title{A Maxwell-Like Hydrodynamic Description of Rotation-Velocity Patterns in Spiral Galaxies}
\author{Bogdan {\L}obodzi\'nski}
\email[]{lobodzinskibogdan@gmail.com}
\noaffiliation

\date{\today}

\begin{abstract}
We present a regularized classical-fluid description of spiral-galaxy rotation curves based on a Maxwell-like reformulation of fluid dynamics and a Boltzmann transport approximation for turbulent disk gas. A vorticity field constrained by boundary data near the galactic center is fitted to IC~0342, NGC~0660, NGC~1365, NGC~5194, NGC~5457, NGC~5236, and the Milky Way. The analytical model reproduces the main inner and outer features of the measured curves, but its phenomenological agreement does not by itself determine the underlying mass distribution or exclude dark components.
\end{abstract}


\maketitle

\section{MOTIVATION AND OVERVIEW}

Spiral-galaxy rotation curves are commonly interpreted through dark matter \cite{darkmatter}, modified gravity or MOND \cite{mond1}, or gravitomagnetic effects whose relevance to disk dynamics remains disputed \cite{gravmag_pro,gravmag_against}. Mass models can reproduce an observed curve by construction \cite{classical1}, but they do not explain the origin of its tangential profile.

We instead examine a classical, Maxwell-like description of collisional disk gas, following the fluid-dynamical analogies of Refs.~\cite{Maxwell_Navier_Stokes_Marmanis,Fluid_Maxwell_eqs_Kambe}. The interstellar medium is represented by an idealized turbulent component containing gas, dust, and molecular clouds. Central boundary conditions generate a vorticity perturbation whose transport through the disk produces an analytical rotation-velocity profile. This compact formulation makes the modeled transport mechanism explicit, in contrast to full numerical simulations in which the individual contribution can be difficult to isolate.

The regularized solution is tested against IC~0342, NGC~0660, NGC~1365, NGC~5194, NGC~5457, NGC~5236, and the Milky Way. Agreement with these curves is phenomenological: it neither constitutes a baryonic mass census nor excludes dark components.

\section{MODEL DESCRIPTION}

Galactic velocities of order \(100\)--\(300\,\mathrm{km\,s^{-1}}\) justify a non-relativistic treatment; radiative and relativistic corrections and direct star--gas interactions are neglected. We distinguish a nearly collisionless stellar population from a collisional component of molecular clouds, gas, and dust.

The system consists of a central core of radius \(r_1\) and mass scale \(M_0\), whose detailed dynamics are not resolved here, and a thin axisymmetric disk extending to \(r_2\), with \(h\ll r_2\) and no vertical motion. Away from the center, the collisional component is treated as an incompressible turbulent fluid with velocity \(\vec u(\vec r,t)\), pressure \(p(\vec r,t)\), density \(\rho\), and gravitational potential \(\Psi_0\):
\begin{equation}
\label{NavierStokes1a}
\partial_t\vec u
=
-\left(\vec u\cdot\vec\nabla\right)\vec u
-\vec\nabla\left(\frac p\rho\right)
-\vec\nabla\Psi_0 .
\end{equation}

Following the Maxwell-like formulation of fluid dynamics \cite{Maxwell_Navier_Stokes_Marmanis,Fluid_Maxwell_eqs_Kambe}, we introduce the Lamb vector
\begin{equation}
\label{fluid_Maxwell_2}
\vec L_g=-\partial_t\vec u-\vec\nabla\Psi,
\qquad
\vec\nabla\cdot\vec L_g=Q,
\end{equation}
where
\[
\Psi=\frac p\rho+\Psi_0,
\qquad
Q=-\partial_t(\vec\nabla\cdot\vec u)-\vec\nabla^2\Psi .
\]
For the vorticity field \(\vec H_g=\vec\nabla\times\vec u\), the following relations hold:
\begin{eqnarray}
\partial_t\vec H_g
&=&-\vec\nabla\times(\vec H_g\times\vec u),
\label{NavierStokes2a}\\
\vec\nabla\cdot\vec H_g&=&0,
\label{maxwell1b}\\
a_0^2\vec\nabla\times\vec H_g-\partial_t\vec L_g
&=&\vec J_g,
\label{maxwell1c}
\end{eqnarray}
where \(a_0\) is the sound speed in the uniform fluid at rest.

A test mass \(m\), moving with local velocity \(\vec v\) relative to the field velocity \(\vec u\), experiences
\begin{equation}
\label{lorentz2}
\vec F_g=m\vec L_g+m(\vec v\times\vec H_g).
\end{equation}
The fields \(\vec L_g\) and \(\vec H_g\) play roles analogous to electric and magnetic fields, respectively.

The axial symmetry of \(\vec H_g\) breaks the spherical symmetry of the central gravitational field and allows a current density \(\vec J_g\) to be generated in the disk plane. All further calculations are restricted to cylindrical coordinates \((r,\phi)\).

The proposed formalism is based on the Boltzmann kinetic equation for the turbulent interstellar gaseous medium. The turbulent current vector is related to disturbances of the Reynolds stress tensor and cannot generally be determined uniquely from \(\vec L_g\) and \(\vec H_g\) \cite{turbulent_current_vector,Fluid_Maxwell_eqs_Kambe}. In the calculation below, \(\vec J_g\) is therefore treated as a phenomenological source constrained by the transport assumptions, rather than as a quantity derived uniquely from the Boltzmann equation.

In the region \(r_1<r<r_2\), where the motion of molecular clouds is non-relativistic, the Boltzmann equation is
\begin{equation}
\partial_t f+(\vec u+\vec v)\cdot\vec\nabla f+
\left[
-m\vec\nabla\Psi(\vec r)+\vec F_g
-m\partial_t\vec u
-m(\vec u+\vec v)\cdot\vec\nabla\vec u
\right]
\cdot\partial_{\vec p}f
=
\left.\frac{df}{dt}\right|_{\rm coll},
\end{equation}
where \(f(\vec r,\vec p,t)\) is the distribution function, \(\vec p=m\vec v\) is the momentum relative to the background field, and \(\vec v\) is the velocity relative to \(\vec u\). The total local velocity is \(\vec W=\vec u+\vec v\), while the mean velocity is \(\vec V=\vec u+\langle\vec v\rangle\). The last two terms in the momentum bracket arise from the coordinate transformation to the moving, spatially nonuniform background frame.

In the binary elastic-collision approximation, the collisional term is described by the Bhatnagar--Gross--Krook (BGK) relaxation model \cite{BGK}:
\begin{equation}
\label{bgk_1}
\left.\frac{df}{dt}\right|_{\rm coll}
=-\frac{f-f_0}{\tau}.
\end{equation}
The distribution \(f_0\) describes the coarse-grained equilibrium state, and \(\tau\) is the corresponding relaxation time. For a turbulent flow, the equilibrium distribution is coarse-grained and the relaxation time is the turbulent relaxation time \(\tau_{\rm turb}\) \cite{turbulent_flow}. Hence
\begin{equation}
\tau=\tau_{\rm turb}.
\end{equation}
The Boltzmann equation for turbulent molecular clouds therefore becomes
\begin{equation}
\label{boltzmann1}
\partial_t f+(\vec u+\vec v)\cdot\vec\nabla f+
\left[
-m\vec\nabla\Psi(\vec r)+\vec F_g
-m\partial_t\vec u
-m(\vec u+\vec v)\cdot\vec\nabla\vec u
\right]
\cdot\partial_{\vec p}f
=
-\frac{f-f_0}{\tau_{\rm turb}}.
\end{equation}

For a small deviation from equilibrium, we write
\begin{equation}
\label{expansion1}
f=f_0+f_1,
\end{equation}
where \(f_0\) is the equilibrium distribution and \(f_1\) is its perturbation. Substitution into eq.~\eqref{boltzmann1} gives
\begin{equation}
\label{boltzmann2}
\begin{aligned}
&\underbrace{\left[
\partial_t f_0
+\vec W\cdot\vec\nabla f_0
+m\left(
-\vec\nabla\Psi
-\partial_t\vec u
-(\vec W\cdot\vec\nabla)\vec u
\right)\cdot\partial_{\vec p}f_0
\right]}_{\mathrm{A1}}
\\
&\quad+\underbrace{\left[
\partial_t f_1
+\vec W\cdot\vec\nabla f_1
+m\left(
-\vec\nabla\Psi
-\partial_t\vec u
-(\vec W\cdot\vec\nabla)\vec u
\right)\cdot\partial_{\vec p}f_1
+\vec F_g\cdot\partial_{\vec p}f_0
+\vec F_g\cdot\partial_{\vec p}f_1
+\frac{f_1}{\tau_{\rm turb}}
\right]}_{\mathrm{A2}}=0,
\end{aligned}
\end{equation}
where \(\vec W=\vec u+\vec v\). The term A1 describes the zeroth-order balance, while A2 contains the turbulent perturbation and its coupling to the fields \(\vec L_g\) and \(\vec H_g\).

For a weak perturbation, we adopt the phenomenological first-order ansatz
\begin{equation}
\label{boltzmann4a}
f_1(\vec r,\vec p)
=\tau_{\rm turb}
(\partial_\epsilon f_0)
(\vec v\cdot\vec\Lambda)m
=\tau_{\rm turb}
(\partial_\epsilon f_0)
(\vec p\cdot\vec\Lambda),
\qquad
\epsilon=\frac{p^2}{2m},
\end{equation}
where \(\vec\Lambda(\vec r)\) describes the spatial variation that drives the perturbation of the equilibrium state.

The Ohm-like relation for the turbulent mass flux is obtained from the perturbation equation A2 in eq.~\eqref{boltzmann2}. The zeroth-order terms A1 are assumed to satisfy the equilibrium balance. We substitute ansatz~\eqref{boltzmann4a} into A2, retain terms linear in \(\vec L_g\), \(\vec H_g\), and \(f_1\), and neglect products of perturbation fields. Multiplying the resulting equation by the particle velocity and integrating over momentum gives, to first order, a relation for the turbulent mass-flux density
\begin{equation}
\vec J_g=\int m\vec v\,f_1\,d^3p.
\end{equation}
After identifying the coefficient of the driving field with the effective conductivity, the relation closes in the form
\begin{equation}
\label{lorentz0}
\vec J_g=\sigma\vec L_g+
\tau_{\rm turb}(\vec J_g\times\vec H_g),
\end{equation}
where \(\sigma=m\rho\tau_{\rm turb}\) is the effective conductivity. Thus, eq.~\eqref{lorentz0} is derived from the perturbative part A2 of the Boltzmann equation together with the ansatz~\eqref{boltzmann4a}. It applies to the collisional component, not to the approximately collisionless stellar population; stars may nevertheless interact with the gas-generated field.

The equations used in the subsequent analysis are
\begin{eqnarray}
\vec\nabla\cdot\vec H_g&=&0,
\label{maxwell_a}\\
\vec\nabla\times\vec L_g+\partial_t\vec H_g&=&0,
\label{maxwell_b}\\
a_0^2\vec\nabla\times\vec H_g-\partial_t\vec L_g
&=&\vec J_g,
\label{maxwell_c}\\
\vec J_g&=&\sigma\vec L_g+
\tau_{\rm turb}(\vec J_g\times\vec H_g).
\label{maxwell_d}
\end{eqnarray}
Eliminating \(\vec L_g\) and \(\vec J_g\) gives
\begin{equation}
\label{H_1}
\sigma\partial_t\vec H_g+\partial_t^2\vec H_g
=a_0^2\vec\nabla^2\vec H_g+
\tau_{\rm turb}\vec\nabla\times
(\vec J_g\times\vec H_g),
\qquad
\sigma=m\rho\tau_{\rm turb}.
\end{equation}

Using
\(m\approx2\times10^{34}\,\mathrm{kg}\),
\(\rho\approx10^{-41}\,\mathrm{cloud\,m^{-3}}\),
\(\tau_{\rm turb}\approx3\times10^{12}\,\mathrm{s}\),
and \(a_0\approx200\,\mathrm{m\,s^{-1}}\),
the term \(\partial_t^2\vec H_g\) is neglected relative to \(\sigma\partial_t\vec H_g\). The resulting equation for the vorticity field is
\begin{equation}
\label{final_H}
\partial_t\vec H_g=
\frac{a_0^2}{\sigma}\vec\nabla^2\vec H_g+
\frac{\tau_{\rm turb}}{\sigma}
\vec\nabla\times(\vec J_g\times\vec H_g).
\end{equation}

\section{RESULTING VORTICITY FIELD IN THE GALAXY SYSTEM}

We obtain the vorticity field by solving eq.~ (\ref{final_H}). Under stationary conditions, eq.~ (\ref{maxwell_c}) implies $\vec{\nabla}\cdot\vec J_g=0$, giving
\begin{equation}\label{eqjr}
{J_{\epsilon}}_{r}=\epsilon\frac{J_0}{4\pi r},
\end{equation}
where $\epsilon=\pm1$ selects outward or inward transport and $J_0$ is a model parameter. The two signs correspond to inward and outward spiral-flow branches fixed by the boundary data.

Introducing the radial components of the velocity ${J_{\epsilon}}_{r}$ into the equation (\ref{final_H}) and approximating the $r$-component of the vorticity field as ${H_{g}}_{r} = 0$, 
which was justified by the earlier assumption of neglecting the mass motion along the $z$-axis,
we get the differential equation for the $z$-component of the vorticity field ${H_{g}}_{z}$
\begin{equation}\label{Halone01zcomp}
\partial_{t} {H_{g\epsilon}}_{z} -
\frac{1}{\sigma} \left( \partial_{r}^{2} {H_{g\epsilon}}_{z} \right)  - \frac{1}{\sigma}\frac{1 - \epsilon B_{0}}{r} \left( \partial_{r} {H_{g\epsilon}}_{z} \right) = 0,
\end{equation}
where we renamed the radial component of the vorticity field ${H_{g}}_{z}$ by ${H_{g\epsilon}}_{z}$. The index 
$\epsilon\left(=\pm 1\right)$ distinguish between fields created by the inward and outward mass flows.
The cooperativity parameter
\begin{equation}\label{betacoeffs}
B_{0} = \frac{J_{0} \tau_{turb}}{4 \pi a_{0}^{2}} .
\end{equation}

The general solution of eq. (\ref{Halone01zcomp}) can be written as 

\begin{equation}\label{Halone01zsolution1}
{H_{g\epsilon}}_{z}\left(r,t\right) =  F\left(t\right) G_{\epsilon}\left(r\right),
\end{equation}
the factor $F\left(t\right)$ plays the role of the field amplitude.
The equation (\ref{Halone01zcomp}) can be rewritten to the form 

\begin{equation}\label{Halone02zcomp}
\frac{\partial_{t} F\left(t\right)}{F\left(t\right)} =
\frac{1}{\sigma} \frac{\left( \partial_{r}^{2} G_{\epsilon}\left(r\right) \right)}{G_{\epsilon}\left(r\right)} +
\frac{1}{\sigma} \frac{1 - \epsilon B_{0}}{r} \frac{\left( \partial_{r} G_{\epsilon}\left(r\right) \right)}{G_{\epsilon}\left(r\right)} = 
\pm \lambda^{2},
\end{equation}
The argument $\lambda$ is the integration constant and is a free parameter in our model.
Solutions with $\lambda^{2}$ lead to explosion with the time $t$ therefore we limit the solution of the equation (\ref{Halone02zcomp}) to the case with $-\lambda^{2}$.  
Obtained solutions are: 

\begin{eqnarray}
&&
F\left(t\right) = e^{-\lambda^2 t} \label{Halone02Fsol} \\
&&
G_{\epsilon}\left(r\right) = \left(\left(r\right)^{\frac{B_{0}}{2}\epsilon}\right)
\left( 
C_{1} J_{-\frac{B_{0}}{2}\epsilon }\left( \frac{\lambda r}{\sqrt{\nu}} \right) +
C_{2} J_{ \frac{B_{0}}{2}\epsilon }\left( \frac{\lambda r}{\sqrt{\nu}} \right) \right)\label{Halone02Gsol},
\end{eqnarray}

where $C_{1,2}$ are the integration constants, and $\nu\equiv\frac{1}{\sigma}$.

We interpret $r_1$ as the transition to the modeled disk flow and $r_2$ as its outer boundary. The constants $C_1$ and $C_2$ follow from vorticity conditions at these radii. 
At $r=r_1$, the boundary condition is
\begin{equation}\label{boundary_r1}
F\left(t\right) G_{\epsilon}\left(r_{1}\right) = e^{-\lambda^2 t} \left(\left(r_{1}\right)^{\frac{B_{0}}{2}\epsilon}\right)
\left( 
C_{1} J_{-\frac{B_{0}}{2}\epsilon }\left( \frac{\lambda r_{1}}{\sqrt{\nu}} \right) +
C_{2} J_{ \frac{B_{0}}{2}\epsilon }\left( \frac{\lambda r_{1}}{\sqrt{\nu}} \right) \right) = \vec{\nabla} \times \vec{u}\left(r\right)|_{r=r_{1}}
\end{equation}
where $\vec{u}\left(r\right)|_{r=r_{1}}$ is a tangential velocity of the gas at a distance of $r_{1}$ from the center of the galaxy. 
The boundary velocity for the circulation component is parameterized at
$r=r_1$ by a Newtonian-like relation,
\begin{equation}\label{boundary_u1}
u_1 \equiv u(r_1)
\simeq \sqrt{\frac{G M_{\rm turb}}{r_1}}.
\end{equation}
Here $G$ is the gravitational constant. The corresponding boundary
vorticity is
\begin{equation}\label{boundary_h0}
H_0
=
\left.\frac{1}{r}\frac{d(ru)}{dr}\right|_{r_1}
=
\frac{1}{2}
\sqrt{\frac{G M_{\rm turb}}{r_1^3}}.
\end{equation}

The independent phenomenological parameter $M_{\rm turb}$ sets an effective mass-like scale for the circulation boundary velocity. It is not a direct measure of the enclosed gravitational or molecular-cloud mass, since shocks, outflows, supernovae, bar-driven inflows, and other non-circular motions can affect the central kinematics. Thus, in general, $M_{\rm turb}\neq M_0$; only a quiescent central region need approximate $M_{\rm turb}\approx M_0$.

At the outer boundary we require vanishing vorticity, corresponding to the assumption that the radial and rotational speeds become comparable to the thermal speed:
\begin{equation}\label{boundary_r2}
F\left(t\right) G_{\epsilon}\left(r_{2}\right) = e^{-\lambda^2 t} \left(\left(r_{2}\right)^{\frac{B_{0}}{2}\epsilon}\right)
\left( 
C_{1} J_{-\frac{B_{0}}{2}\epsilon }\left( \frac{\lambda r_{2}}{\sqrt{\nu}} \right) +
C_{2} J_{ \frac{B_{0}}{2}\epsilon }\left( \frac{\lambda r_{2}}{\sqrt{\nu}} \right) \right) = 0
\end{equation}

In both cases (\ref{boundary_r1} and \ref{boundary_r2}) we can omit the time factor ($F\left(t\right)$), which in the case of (\ref{boundary_r1}) is approximately equal to the time evolution of velocity $\vec{u}\left(r_{1}\right)$.
This allows to determine the integration constants $C_{1}$ and $C_{2}$ in form
\begin{eqnarray}
&&
C_{1} = H_{0} \frac{r_{1}^{-B_{0}\epsilon/2} J_{\frac{B_{0}}{2}\epsilon }\left( \frac{\lambda r_{2}}{\sqrt{\nu}} \right)}{
J_{-\frac{B_{0}}{2}\epsilon }\left( \frac{\lambda r_{1}}{\sqrt{\nu}} \right) 
J_{\frac{B_{0}}{2}\epsilon }\left( \frac{\lambda r_{2}}{\sqrt{\nu}} \right) - 
J_{\frac{B_{0}}{2}\epsilon }\left( \frac{\lambda r_{1}}{\sqrt{\nu}} \right) 
J_{-\frac{B_{0}}{2}\epsilon }\left( \frac{\lambda r_{2}}{\sqrt{\nu}} \right)} \label{C1} \\
&&
C_{2} = -H_{0} \frac{r_{1}^{-B_{0}\epsilon/2} J_{-\frac{B_{0}}{2}\epsilon }\left( \frac{\lambda r_{2}}{\sqrt{\nu}} \right)}{
J_{-\frac{B_{0}}{2}\epsilon }\left( \frac{\lambda r_{1}}{\sqrt{\nu}} \right) 
J_{\frac{B_{0}}{2}\epsilon }\left( \frac{\lambda r_{2}}{\sqrt{\nu}} \right) - 
J_{\frac{B_{0}}{2}\epsilon }\left( \frac{\lambda r_{1}}{\sqrt{\nu}} \right) 
J_{-\frac{B_{0}}{2}\epsilon }\left( \frac{\lambda r_{2}}{\sqrt{\nu}} \right)} \label{C2},
\end{eqnarray}.

\section{MOTION IN THE GRAVITOMAGNETIC FIELD}

In the following derivation, we use the definitions
\begin{equation}
\vec v=\frac{\vec p}{m},
\qquad
\vec V=\vec u+\langle\vec v\rangle,
\end{equation}
where $\vec V$ is the total mean velocity, $\vec v$ is the velocity relative to the background field $\vec u$, and $\vec p$ is the relative momentum. We define the mass density and pressure tensor by
\begin{equation}
\rho=\int m f\,d^3W,
\qquad
\mathsf P
=\int m(\vec W-\vec V)(\vec W-\vec V)f\,d^3W,
\end{equation}
with $\vec W=\vec u+\vec v$ denoting the total particle velocity.

Applying the first moment of the Boltzmann equation~\eqref{boltzmann1} and using the continuity equation,
\begin{equation}
\frac{\partial\rho}{\partial t}+\nabla\cdot(\rho\vec V)=0,
\end{equation}
yields the Jeans--Navier--Stokes equation
\begin{equation}
\rho\left[
\frac{\partial\vec V}{\partial t}
+(\vec V\cdot\nabla)\vec V
\right]
=
-\nabla\cdot\mathsf P
-\rho\nabla\Psi
+\rho\vec L_g
+\rho(\vec V-\vec u)\times\vec H_g.
\end{equation}
Thus, the background velocity $\vec u$ enters the magnetic-like force through the relative mean velocity $\vec V-\vec u$ and through the fields
\begin{equation}
\vec H_g=\nabla\times\vec u,
\qquad
\vec L_g=-\partial_t\vec u-\nabla\Psi.
\end{equation}

For an axisymmetric disk, we take $V_z=0$ and $\vec H_g=H_{gz}\vec e_z$, and average the equations over the vertical direction. The radial and azimuthal Jeans equations are
\begin{equation}
\begin{aligned}
&\frac{\partial V_r}{\partial t}
+V_r\frac{\partial V_r}{\partial r}
-\frac{V_\phi^2}{r}
\\
&\quad=
-\frac{1}{\rho}
\left[
\frac{\partial P_{rr}}{\partial r}
+\frac{P_{rr}-P_{\phi\phi}}{r}
\right]
-\frac{\partial\Psi}{\partial r}
+L_r
+(V_\phi-u_\phi)H_{gz},
\end{aligned}
\end{equation}
and
\begin{equation}
\label{momentum_eq_1}
\begin{aligned}
&\frac{\partial V_\phi}{\partial t}
+V_r\frac{\partial V_\phi}{\partial r}
+\frac{V_rV_\phi}{r}
\\
&\quad=
-\frac{1}{\rho}
\left[
\frac{\partial P_{r\phi}}{\partial r}
+\frac{2P_{r\phi}}{r}
\right]
+L_\phi
-(V_r-u_r)H_{gz}.
\end{aligned}
\end{equation}
where
the $P_{r\phi}$ component is calculated as
\begin{equation}
P_{r\phi}
=\int m(W_r-V_r)(W_\phi-V_\phi)f\,d^3W
=\rho\left(
\langle W_rW_\phi\rangle-V_rV_\phi
\right)
=\rho\left(
\langle v_rv_\phi\rangle
-\langle v_r\rangle\langle v_\phi\rangle
\right).
\end{equation}
We assume a negligible off-diagonal pressure component, $P_{r\phi}=0$, as adopted in the fit. The azimuthal equation then reduces to
\begin{equation}
\frac{\partial V_\phi}{\partial t}
+V_r\frac{\partial V_\phi}{\partial r}
+\frac{V_rV_\phi}{r}
=L_\phi-(V_r-u_r)H_{gz}.
\end{equation}

The radial velocity relative to the background is determined from the continuity equation and the coefficients introduced in eq.~\eqref{eqjr}. We apply additional conditions
\begin{equation}
V_r-u_r=\langle v_r\rangle=\frac{\gamma}{r},
\qquad
u_r=0,
\qquad
L_\phi=0,
\qquad
\gamma=B_0\,\nu\,\epsilon.
\end{equation}
Hence $V_r=\gamma/r$, and the azimuthal momentum equation becomes
\begin{equation}\label{momentum_eq}
\partial_t V_\phi
+\frac{\gamma}{r}\,\partial_r V_\phi
+\frac{\gamma}{r^2}V_\phi
+\frac{\gamma}{r}H_{gz}=0.
\end{equation}
Here $V_\phi$ is the total rotational velocity fitted to the observational data.

We assume the separable forms
$$
H_{gz}(r,t)=F(t)G_\epsilon(r),
\qquad
V_\phi(r,t)=F(t)\widehat V_\phi(r).
$$
Substitution gives
\begin{equation}\label{solution_momentum_eq_1}
\widehat V_\phi(r)
=
\frac{r_1}{r}
e^{-q(r^2-r_1^2)}
\widehat V_\phi(r_1)
-\frac{e^{qr^2}}{r}
\int_{r_1}^{r}
e^{-qs^2}G_\epsilon(s)\,s\,ds,
\end{equation}
where
\begin{equation}\label{q_variable}
q=\frac{\epsilon\lambda^2}{B_0\nu} = \frac{\epsilon\lambda^2 m\rho\tau_{\rm turb}}{B_0}. 
\end{equation}

Adding the Newtonian contribution associated with the central mass gives
\begin{equation}\label{solution_momentum_eq}
\widehat V_\phi(r)
=
\sqrt{\frac{GM_{0}}{r}}
+\frac{r_1}{r}
e^{-q(r^2-r_1^2)}
\widehat V_\phi(r_1)
-\frac{e^{qr^2}}{r}
\int_{r_1}^{r}
e^{-qs^2}G_\epsilon(s)\,s\,ds.
\end{equation}

\subsection{Regularization of the central region}\label{subsec:regularization}

The complete circular-velocity model is
\begin{equation}\label{solution_momentum_eq_detail}
\widehat V_\phi(r)
=
\sqrt{\frac{GM_{0}}{r}}
+\frac{r_1}{r}
e^{-q(r^2-r_1^2)}
\widehat V_\phi(r_1)
-\frac1r
\int_{r_1}^{r}
x^{p+1}
e^{-q(r^2-x^2)}
\left[
C_1J_{-p}(bx)+C_2J_p(bx)
\right]dx,
\end{equation}
where
$$
\widehat V_\phi(r_1)
=
\sqrt{\frac{GM_{turb}}{r_1}},
$$
and $M_{0}$ and $M_{turb}$ are masses associated with the core and gaseous components, respectively.
Definition of $b$ coefficient is
\begin{equation}\label{b_variable}
b =\frac{\lambda}{\sqrt{\nu}} =  \lambda\sqrt{m\rho\tau_{\rm turb}}
\end{equation}

The point-mass terms scale as $r^{-1/2}$ and $r^{-1}$ and must be regularized below the observational resolution. We use Plummer softening \cite{Plummer_softening} as a continuous numerical extension, not as an additional interaction. Its enclosed-mass function is
\begin{equation}\label{plummer_1}
f(r)=\frac{r^3}{(r^2+a_{\rm cut}^2)^{3/2}},
\end{equation}
where $a_{\rm cut}$ is the softening radius.

The Newtonian term is replaced by
\begin{equation}\label{newton_plummer_1}
V_{\rm Pl}(r)
=
\sqrt{\frac{GM_{0}\,f(r)}{r}}
=
\sqrt{GM_{0}}\,
\frac{r}{(r^2+a_{\rm cut}^2)^{3/4}}.
\end{equation}
The factor $1/r$ in the circulation term is replaced by
\begin{equation}\label{bessel_plummer_1}
g(r)=\frac{f(r)}{r}
=\frac{r^2}{(r^2+a_{\rm cut}^2)^{3/2}}.
\end{equation}

Thus $V_{\rm Pl}\approx\sqrt{GM_0/r}$ for $r\gg a_{\rm cut}$ and $V_{\rm Pl}\propto r$ for $r\ll a_{\rm cut}$. The same softening is applied to the circulation term. The boundary data for the Bessel part are imposed at
\begin{equation}\label{reg_1}
r_b=\max(a_{\rm cut},r_1).
\end{equation}

The central region is defined by the regularization radius $r_b$.
The parameter $M_0$ characterizes the softened central potential. For the
Plummer profile, the mass enclosed within $r_b$ is smaller than $M_0$ and is
given by
\begin{equation}
M(<r_b)=M_0\,
\frac{r_b^3}{(r_b^2+a_{\rm cut}^2)^{3/2}}.
\end{equation}

If $a_{\rm cut}>r_1$, the point $r_1$ lies inside the softened core and is not used as the lower boundary of the analytical solution. The velocity and vorticity of the softened flow at $r_b$ are
\begin{equation}\label{reg_const_1}
v_1 \approx
\frac{\sqrt{GM_{turb}}\,r_b}
{(r_b^2+a_{\rm cut}^2)^{3/4}},
\end{equation}
and
\begin{equation}\label{reg_const_2}
h_0=
\left.\frac1r\frac{d(rv)}{dr}\right|_{r_b}
=
\sqrt{GM_{turb}}\,
\frac{\frac12r_b^2+2a_{\rm cut}^2}
{(r_b^2+a_{\rm cut}^2)^{7/4}}.
\end{equation}
The determinant and Bessel coefficients are
\begin{equation}\label{reg_const_3}
D=
J_{-p}(br_b)J_p(br_2)
-J_p(br_b)J_{-p}(br_2),
\end{equation}
\begin{equation}\label{reg_const_4}
C_1=\frac{h_0}{r_b^p}\frac{J_p(br_2)}{D},
\qquad
C_2=-\frac{h_0}{r_b^p}\frac{J_{-p}(br_2)}{D}.
\end{equation}
Thus $v_1$, $h_0$, $C_1$, and $C_2$ are evaluated at $r_b$, and the integral starts at $r_b$. The velocity boundary is fixed by $M_0$, whereas the vorticity boundary is fixed by $M_{\rm turb}$. In the limit $a_{\rm cut}\to0$ and $r_b\to r_1$, the expressions recover the unsoftened analytic form while retaining these two distinct mass scales.

The regularized solution is
\begin{equation}\label{reg_solution_momentum_eq_detail}
\widehat V_\phi(r)
=
\underbrace{
\sqrt{\frac{GM_{0}\,f(r)}{r}}
}_{\mathrm{Newtonian}}
+
\underbrace{
v_1\frac{g(r)}{g(r_b)}
e^{-q(r^2-r_b^2)}
-\frac1r
\int_{r_b}^{r}
x^{p+1}
e^{-q(r^2-x^2)}
\left[
C_1J_{-p}(bx)+C_2J_p(bx)
\right]dx
}_{\mathrm{Bessel}}.
\end{equation}
for $r\ge r_b$. For $r<r_b$, the integral is omitted and the regularized circulation term is
\begin{equation}
v_1\frac{g(r)}{g(r_b)}
e^{-q(r^2-r_b^2)}.
\end{equation}
This expression equals $v_1$ at $r=r_b$ and vanishes at the origin.

The velocity is continuous at $r_b$, although its derivative and vorticity may change discontinuously. The radius $r_b$ should therefore be interpreted as a transition radius rather than an exact physical boundary. The cutoff radius is fixed by the spatial resolution of the observations, for example
$$
a_{\rm cut}=\kappa\,\min r_{\rm obs},
$$
and is not treated as an additional fitted parameter.

Fitting the regularized rotational velocity $\widehat V_\phi(r)$ given by eq.~ \eqref{reg_solution_momentum_eq_detail} to the observational data requires determining the parameters
$$
r_1,\quad r_2,\quad p,\quad b,\quad q,\quad N,\quad M,
$$
where $r_1$ and $r_2$ are expressed in kpc, $b$ and $q$ are model parameters, and $N$ and $M$ are dimensionless mass factors. The masses of the core and disk are then
$$
M_0=M_{Sun} M,
\qquad
M_{\rm turb}=M_{Sun} N,
$$
respectively. The cutoff radius $a_{\rm cut}$ is fixed by the spatial resolution of the observations rather than fitted; in practice, we set $a_{\rm cut}=\kappa\,\min r_{\rm obs}$, with $\kappa$ treated as a constant for a given fitting test. The effective boundary radius is $r_b=\max(r_1,a_{\rm cut})$, at which the velocity and vorticity used to determine $C_1$ and $C_2$ are evaluated.

To compare the predicted circular velocities with observations, we use data for IC~0342, NGC~660, NGC~1365, NGC~5194, NGC~5457, NGC~5236, and the Milky Way. The data are taken from Ref.~\cite{rotationalcurves}.

\subsection{Fitting rotational velocities}
\label{subsec:fitting}

For each galaxy, we fitted the regularized rotation curve in eq.~\eqref{reg_solution_momentum_eq_detail} to Sofue's observational data \cite{SofueData}. The six parameters optimized in the fit were $r_2$, $p$, $b$, $q$, $N$, and $M$; the corresponding mass scales were $M_{\rm turb}=N M_{\rm Sun}$ and $M_0=M M_{\rm Sun}$. The inner radius was fixed at $r_1=2.0\times10^{-9}$~kpc. The softening radius $a_{\rm cut}$ was not fitted; it was fixed as a fraction of the smallest observed radius, $a_{\rm cut}=\kappa\min(r_{\rm obs})$, where $\kappa$ was held constant for each fitting run. We evaluated the velocity and vorticity boundary conditions at the derived radius $r_b=\max(r_1,a_{\rm cut})$, from which $C_1$ and $C_2$ were calculated rather than fitted independently.

The optimization was a bounded nonlinear least-squares fit in which each residual was weighted by the local standard deviation estimated from a seven-point window around the corresponding observation. The resulting best-fit parameters are listed in table~\ref{tab:fit_params}. The bounds were imposed to keep the search in the adopted physical and numerical domain, including $N\geq10^2$ and $r_2>50$~kpc; parameters lying close to a bound are not claimed to be uniquely identifiable.

\begin{table*}[ht]
\centering
\caption{Best-fit parameters, boundary radii, and fit quality for the
regularized model. Numerical values are rounded to four significant figures.}
\label{tab:fit_params}
\footnotesize
\setlength{\tabcolsep}{3pt}
\begin{tabular}{@{}lrrrrrrrr@{}}
\hline\hline
Galaxy &
$r_b$ [kpc] &
$r_2$ [kpc] &
$p$ &
$b$ &
$q$ &
$N$ &
$M$ &
RMS [km\,s$^{-1}$] \\
\hline
NGC 0660  & $3.782\times10^{-4}$ & 148.0 & $-0.8246$ & 0.1750 & $-0.01399$ &
$1.856\times10^{11}$ & $1.113\times10^{11}$ & 3.459 \\
IC 0342   & $6.804\times10^{-2}$ & 53.80 & 0.5691 & 0.06025 & 19.96 &
$1.400\times10^{2}$ & $2.321\times10^{8}$ & 4.824 \\
NGC 1365  & $4.175\times10^{-3}$ & 190.1 & 0.5550 & 0.04954 & 0.05003 &
$1.813\times10^{3}$ & $4.424\times10^{8}$ & 10.80 \\
NGC 5194  & $9.776\times10^{-4}$ & 90.23 & $-0.8837$ & 0.5369 & $-0.008232$ &
$4.726\times10^{11}$ & $1.397\times10^{11}$ & 6.890 \\
NGC 5457  & $1.005\times10^{-3}$ & 98.65 & $-0.8721$ & 0.4561 & $-0.01946$ &
$2.553\times10^{11}$ & $8.395\times10^{10}$ & 6.584 \\
NGC 5236  & 0.1243 & 298.8 & 0.4395 & 0.01023 & 0.2497 &
$3.786\times10^{2}$ & $1.344\times10^{9}$ & 6.416 \\
Milky Way & 0.0069 & 153.3 & 0.7114 & 0.06365 & 595.5 &
$4.335\times10^{8}$ & $9.767\times10^{9}$ & 8.330 \\
\hline\hline
\end{tabular}
\end{table*}

\begin{figure*}[!ht]
\centering
\begin{subfigure}{0.497\linewidth}\includegraphics[width=\linewidth,height=0.195\textheight,keepaspectratio]{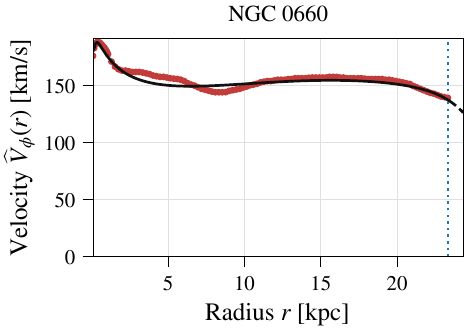}\caption{NGC~0660}\end{subfigure}
\begin{subfigure}{0.497\linewidth}\includegraphics[width=\linewidth,height=0.195\textheight,keepaspectratio]{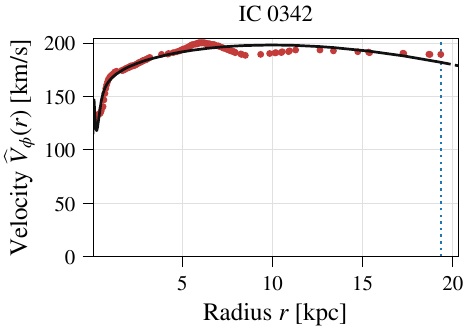}\caption{IC~0342}\end{subfigure}\\
\begin{subfigure}{0.497\linewidth}\includegraphics[width=\linewidth,height=0.195\textheight,keepaspectratio]{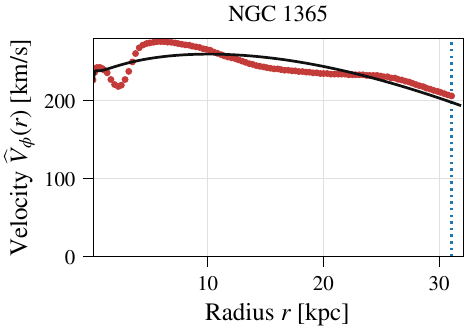}\caption{NGC~1365}\end{subfigure}
\begin{subfigure}{0.497\linewidth}\includegraphics[width=\linewidth,height=0.195\textheight,keepaspectratio]{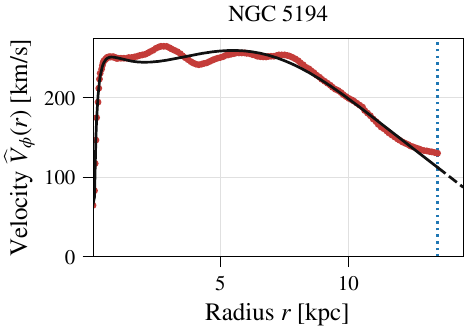}\caption{NGC~5194}\end{subfigure}\\
\begin{subfigure}{0.497\linewidth}\includegraphics[width=\linewidth,height=0.195\textheight,keepaspectratio]{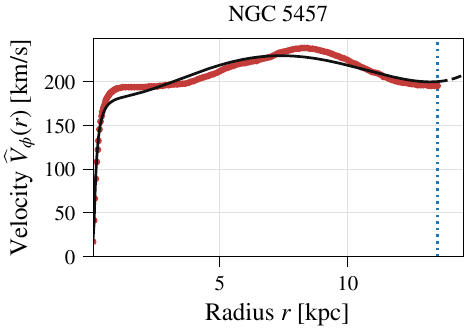}\caption{NGC~5457}\end{subfigure}
\begin{subfigure}{0.497\linewidth}\includegraphics[width=\linewidth,height=0.195\textheight,keepaspectratio]{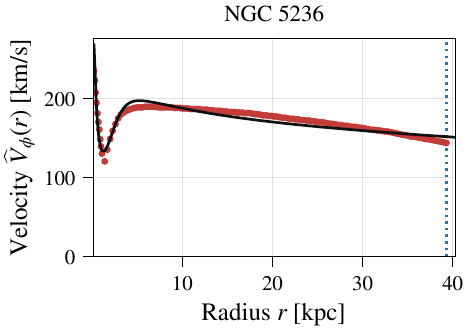}\caption{NGC~5236}\end{subfigure}\\
\begin{subfigure}{0.497\linewidth}\includegraphics[width=\linewidth,height=0.195\textheight,keepaspectratio]{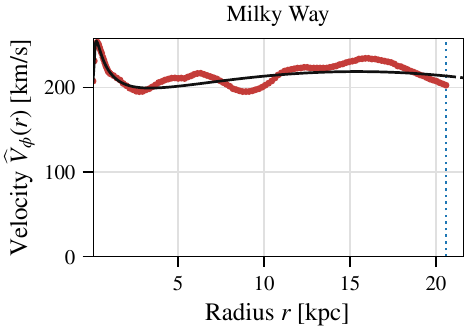}\caption{Milky Way}\end{subfigure}
\caption{Measured rotation curves (red points) and the fitted regularized velocity
(solid black curves). The dashed black curve denotes the extrapolation, while the
dotted blue vertical line marks the maximum observed radius. Data are from
Ref.~\cite{SofueData}.}
\label{fig:fits_all}
\end{figure*}

\begin{figure*}[!ht]
\centering
\begin{subfigure}{0.497\linewidth}\includegraphics[width=\linewidth,height=0.195\textheight,keepaspectratio]{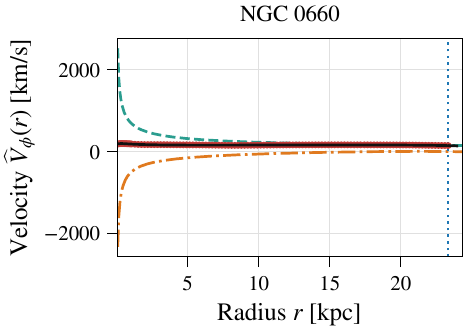}\caption{NGC~0660}\end{subfigure}
\begin{subfigure}{0.497\linewidth}\includegraphics[width=\linewidth,height=0.195\textheight,keepaspectratio]{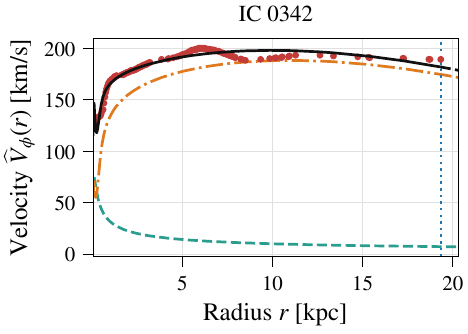}\caption{IC~0342}\end{subfigure}\\
\begin{subfigure}{0.497\linewidth}\includegraphics[width=\linewidth,height=0.195\textheight,keepaspectratio]{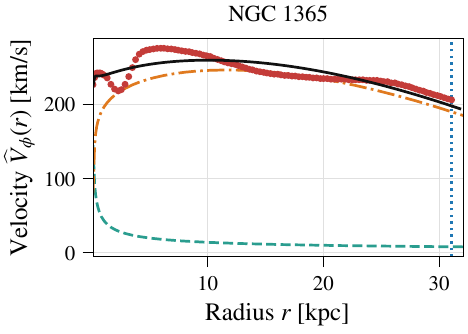}\caption{NGC~1365}\end{subfigure}
\begin{subfigure}{0.497\linewidth}\includegraphics[width=\linewidth,height=0.195\textheight,keepaspectratio]{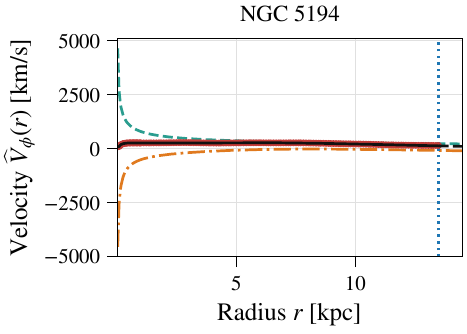}\caption{NGC~5194}\end{subfigure}\\
\begin{subfigure}{0.497\linewidth}\includegraphics[width=\linewidth,height=0.195\textheight,keepaspectratio]{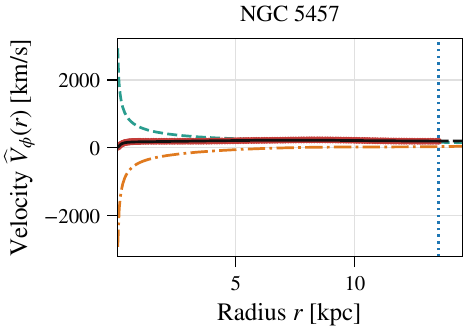}\caption{NGC~5457}\end{subfigure}
\begin{subfigure}{0.497\linewidth}\includegraphics[width=\linewidth,height=0.195\textheight,keepaspectratio]{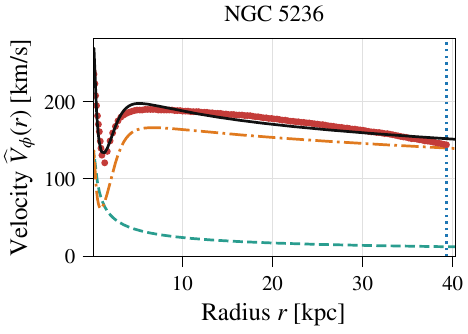}\caption{NGC~5236}\end{subfigure}\\
\begin{subfigure}{0.497\linewidth}\includegraphics[width=\linewidth,height=0.195\textheight,keepaspectratio]{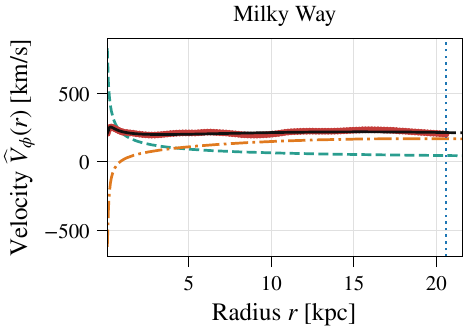}\caption{Milky Way}\end{subfigure}
\caption{Decomposition of the fitted velocity. Red points denote the measurements,
the solid black curve the total fit, the dashed black curve the extrapolation,
the dashed green curve the regularized Newtonian contribution, the dash-dotted
orange curve the Bessel contribution, and the dotted blue vertical line the
maximum observed radius.}
\label{fig:components_all}
\end{figure*}

In all cases, the model reproduces the central rise and the broad shape of
the measured rotation curves (figure~\ref{fig:fits_all}), with RMS residuals
between 3.459 and 10.80~km\,s$^{-1}$. The regularized solution is the sum of
a softened Newtonian contribution and a Bessel contribution
(figure~\ref{fig:components_all}, eq.~\eqref{boltzmann2}). In the inner region, the two terms may have
opposite signs and large individual amplitudes while their sum remains a
smooth, finite velocity. Consequently, this decomposition is mathematical
and should not be interpreted as two independently observable velocity
fields.

In all fitted cases, the outer scale $r_2$ is substantially larger than the
radial range covered by the observations. Because the physical outer
boundaries of galaxies are generally poorly constrained observationally,
$r_2$ should be interpreted as an effective outer scale rather than as a
direct measurement of the galactic disk edge. Within the assumptions of the
model, the fitted values therefore suggest that the characteristic extent
of these systems may be significantly larger than the region currently
probed by observations.

The considerable variation of $q$ (eq.~ \eqref{q_variable}) between galaxies can reflect its strong
dependence on $\lambda^{2}$ and the cloud density $\rho$. Similarly, the spread in $b$
is expected because $b$ (eq.~ \eqref{b_variable}) depends on the turbulent viscosity and hence on the
characteristic turbulent time $\tau_{\rm turb}$, which can differ
substantially among galaxies.

The velocity is represented by a softened Newtonian term and a Bessel transport term (eq.~\eqref{boltzmann2}). These are effective mathematical contributions, not independently observed velocity fields, and local bars, spiral arms, interactions, and asymmetries remain outside the axisymmetric model. Similarly, $M_0=M M_{\rm Sun}$ acts as an effective scaling parameter for the Newtonian component of the velocity profile and, owing to the approximations of the model, should not be identified directly with the mass enclosed within the core radius, $M(<r_b)$.

Extrapolation is damped and comparatively stable for $q>0$; for $q<0$, the factor $e^{-q(r^2-x^2)}$ amplifies numerical and parameter uncertainties, so the dashed curves are restricted and should be interpreted cautiously.

\paragraph*{Notes on individual galaxies.}
NGC~0660, NGC~5194, and NGC~5457 have $q<0$, with
$q=-0.01399$, $-0.008232$, and $-0.01946$, respectively. Their extrapolations
are therefore shown only over restricted intervals and are expected to be
more sensitive to parameter and numerical uncertainties than those with
$q>0$. 

\begin{figure}[ht]
\centering
\includegraphics[width=0.95\linewidth]{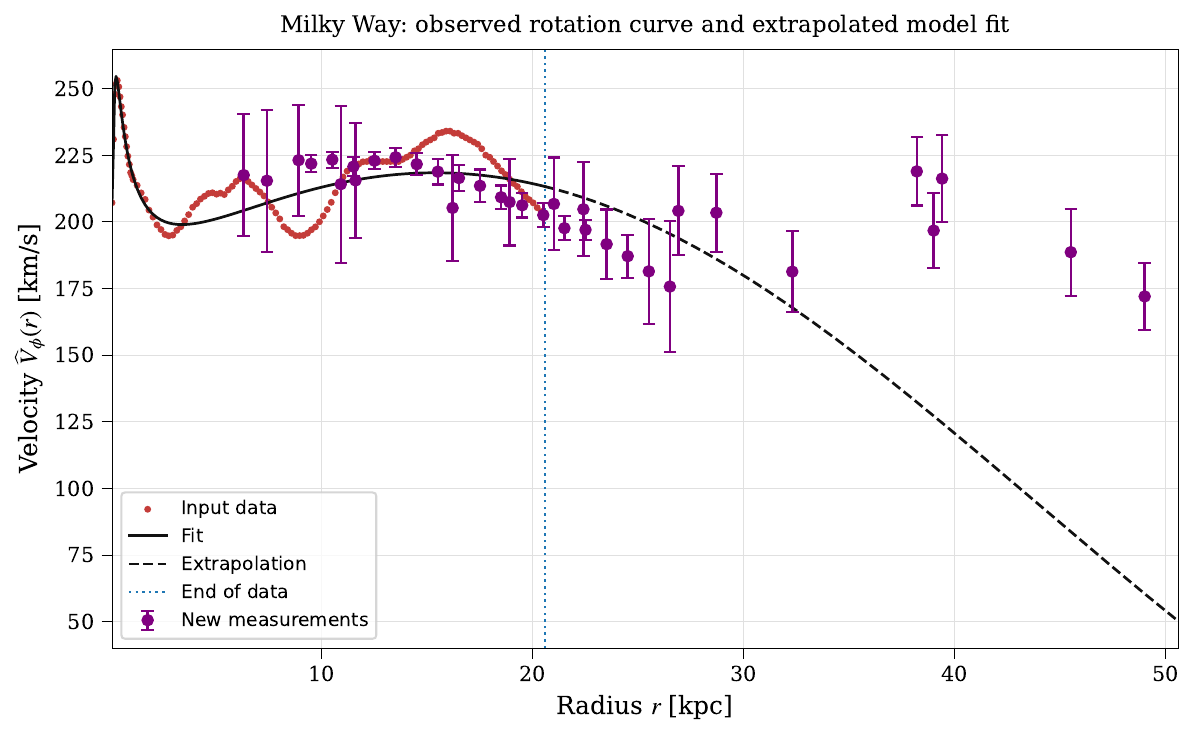}
\caption{Extrapolated Milky Way rotation curve from the present model compared
with independent measurements compiled and discussed in the review of
Ref.~\cite{Melchiorri2026}.}
\label{fig:milkyway_extrapolation_comparison}
\end{figure}

For the Milky Way, ${\rm RMS}=8.330~{\rm km\,s^{-1}}$. figure~\ref{fig:milkyway_extrapolation_comparison} compares the extrapolation with measurements reviewed in Ref.~\cite{Melchiorri2026}. Their dependence on tracer, method, and local asymmetries prevents a single data set from establishing the validity of one physical model; agreement with independent tracers is essential.

\section{CONCLUSIONS}

We have shown that the measured rotation-velocity profiles of spiral galaxies can be reproduced to a useful approximation by a transport mechanism that is not determined solely by the gravitational mass distribution in the galactic disk. In the model presented here, turbulent transport of molecular clouds contributes to the large-scale rotational profile. The Maxwell-like formalism derived from hydrodynamical considerations therefore provides a physical framework in which gaseous transport can participate in shaping the observed rotation curves.

The boundary conditions for turbulent transport are specified through a Newtonian-like parametrization of the velocity in the central gravitational field. The associated parameter $M_{\rm turb}$ represents an effective mass-like scale governing the boundary velocity of the strongly perturbed cloud population. In general, it is not equal to $M_0$. Central molecular-cloud kinematics may be affected by shocks, outflows, supernova-driven disturbances, bar-induced inflows, and other non-circular motions; consequently, $M_{\rm turb}$ should not be interpreted as a direct measurement of the gravitational mass or the literal mass of molecular clouds enclosed within $r_b$.

The regularized Maxwell-like model reproduces the principal features of all seven rotation curves considered here. As listed in table~\ref{tab:fit_params}, the RMS residuals range from $3.459~{\rm km\,s^{-1}}$ for NGC~0660 to $10.80~{\rm km\,s^{-1}}$ for NGC~1365. For IC~0342, NGC~5236, and the Milky Way, the respective RMS values are $4.824$, $6.416$, and $8.330~{\rm km\,s^{-1}}$. This agreement indicates that the analytical form captures the main structure of the inner rise and the extended disk portion of the measured profiles.

The fitted parameters fall into two qualitative branches. NGC~0660, NGC~5194, and NGC~5457 have $p<0$ and $q<0$, whereas IC~0342, NGC~1365, NGC~5236, and the Milky Way occupy the $p>0$, $q>0$ branch. The fitted values of $q$ range from $-0.01946$ to $595.5$, while $b$ ranges from $0.01023$ to $0.5369$. These variations may reflect differences in cloud density, turbulent viscosity, characteristic relaxation time, and transport conditions among the systems.

In every fit, the effective outer scale $r_2$ is substantially larger than the radial range covered by the observations. The fitted values extend from $r_2=53.80~{\rm kpc}$ for IC~0342 to $r_2=298.8~{\rm kpc}$ for NGC~5236. This result is consistent with the possibility that the physically relevant extent of a galactic system can exceed the region traced by direct rotation-curve observations. Within the present model, however, $r_2$ is an effective transport scale rather than a direct measurement of the optical, stellar, or gaseous disk edge.

The distinct parameters $M_0$ and $M_{\rm turb}$ separate the gravitational contribution from the transport properties of the gaseous disk. In several fits, $N$ approaches the adopted lower bound $N=10^2$, indicating that the rotation curves may be relatively insensitive to the absolute normalization of $M_{\rm turb}$ once the other transport parameters are fixed. Within the model, $N\ll M$ may therefore indicate that the central kinematics of the molecular-cloud population is dominated by local gravitational interactions and perturbations associated with nearby objects and structures, while the influence of the central gravitational field represented by $M$ acts primarily as a perturbation. The mass-like parameters should therefore not be equated with independently measured nuclear, bulge, or molecular-cloud masses without additional observational constraints.

Taken together, the results support the hypothesis that turbulent transport and collisional dynamics of molecular clouds can make a significant contribution to galactic rotation-curve morphology. The Maxwell-like description provides a compact analytical framework that reproduces the measured profiles for the selected systems. Comparisons with stellar, molecular-gas, and atomic-gas kinematics, independent baryonic mass profiles, and direct measurements of cloud properties will be required to test the physical interpretation of the transport parameters and to distinguish transport effects from those generated by the gravitational mass distribution.

\end{document}